\documentclass{IEEEoj}

\usepackage{cite}
\usepackage{amsmath,amssymb,amsfonts}
\usepackage{bm}
\usepackage{algorithm}
\usepackage{algorithmic}
\usepackage{graphicx,color}
\usepackage{booktabs}
\usepackage{placeins}
\usepackage{textcomp}
\usepackage{url}
\usepackage[hidelinks]{hyperref}
\usepackage{graphicx}


\def\BibTeX{{\rm B\kern-.05em{\sc i\kern-.025em b}\kern-.08em
T\kern-.1667em\lower.7ex\hbox{E}\kern-.125emX}}

\AtBeginDocument{\definecolor{ojcolor}{cmyk}{0.93,0.59,0.15,0.02}}
\def\OJlogo{\vspace{-4pt}\hskip-4pt\includegraphics[height=18pt]{}}
\graphicspath{{figures/}}
\renewcommand{\OJlogo}{}
\begin{document}

\receiveddate{XX Month, XXXX}
\reviseddate{XX Month, XXXX}
\accepteddate{XX Month, XXXX}
\publisheddate{XX Month, XXXX}
\currentdate{XX Month, XXXX}
\doiinfo{OJCOMS.XXXX.XXXXXXX}

\title{Ray-Tracing-Aware NCR Deployment Optimization}

\author{AYBENIZ METIN\IEEEauthorrefmark{1},
OZAN ALP TOPAL\IEEEauthorrefmark{2},
AND ÖZLEM TUĞFE DEMİR\IEEEauthorrefmark{1}}

\affil{Department of Electrical and Electronics Engineering,
Bilkent University, Ankara, Türkiye
(e-mail: aybeniz.metin@ug.bilkent.edu.tr;
ozlemtugfedemir@bilkent.edu.tr)}

\affil{School of Electrical Engineering and Computer Science,
KTH Royal Institute of Technology, Stockholm, Sweden
(e-mail: oatopal@kth.se)}

\authornote{The work by \"O. T. Demir was supported by the BAGEP Award of the
Science Academy with funding supplied by \"Ozg\"ul ve Arma\u{g}an \c{C}a\u{g}layan Vakf\i.}

\markboth{Ray-Tracing-Aware NCR Deployment Optimization}
{Metin \textit{et al.}}

\begin{abstract}
Network-controlled repeaters (NCRs) are low-complexity nodes that can
improve the coverage of massive MIMO (multiple-input multiple-output)
systems, but their benefit strongly depends on where they are deployed
since an NCR must have good channels to both the base station (BS) and
the user equipments (UEs). In this paper, we propose a ray-tracing-aware
deployment framework to optimize the locations of multiple NCRs in an uplink
multi-user massive MIMO system. Unlike geometric
placement methods, the proposed framework evaluates each candidate
deployment using site-specific ray-traced channels and takes into account
the noise amplified by the NCRs and the interference between the UEs.
Since the NCR locations are fixed while the UE locations change, we
maximize the average sum-rate over many UE locations and add a soft
penalty that discourages placing the NCRs too close to each other. The
resulting nonconvex problem is solved by particle swarm optimization
(PSO). Numerical results in an urban Los Angeles scenario show that the
proposed deployment increases the average sum-rate by up to $23\%$
compared with a geometric K-means deployment. Moreover, with 10 NCRs,
the 10th-percentile user rate is 12\,bit/s/Hz, compared with 10\,bit/s/Hz
for K-means and 1.3\,bit/s/Hz without NCRs.
\end{abstract}


\maketitle

\section{Introduction}
\label{sec:introduction}

\IEEEPARstart{M}{assive} multiple-input multiple-output (MIMO) is a fundamental technology enabling high-capacity fifth generation (5G) mobile networks, as large arrays enable spatial multiplexing, array gain, and
interference suppression~\cite{marzetta2010,larsson2014}. Nevertheless,
the resulting service quality may remain nonuniform in dense
urban environments. Coverage holes and weak direct base station (BS) links can persist
even as the number of co-located BS antennas
increases~\cite{willhammar2025_repeater}.

Cell-free massive MIMO addresses this problem by distributing access
points throughout the service area~\cite{ngo2017_cellfree,interdonato2019_cellfree,demir2021_cellfree_book},
whereas reconfigurable intelligent surfaces modify the propagation
environment through controllable reflections~\cite{wu2020_ris,huang2019_ris}.
Network-controlled repeaters (NCRs) provide a complementary active
solution. An NCR receives, amplifies, and forwards a signal under network
control, offering an additional propagation path for user equipments (UEs) with weak
direct links without requiring the complete
baseband processing and fronthaul infrastructure of an additional BS or
access point~\cite{3gpp_ncr_standard,wen2024_shaping}. Depending on their
deployment, NCRs can therefore improve service for such UEs while
remaining comparatively low-complexity infrastructure elements~\cite{willhammar2025_repeater}.

Repeater location affects the performance of an NCR-assisted network~\cite{demir2026ncr}. In deployed network sites, neither the user distribution nor the geometry from BSs to the UEs is uniform. The performance improvement of NCRs would depend on the quality of both NCR-BS links and NCR-UE links, where either of them can be strong while the other is in outage. The placement decision is further complicated because an
NCR amplifies receiver noise, and every assisted path affects the
multi-user interference covariance at the BS~\cite{ra_mimo_reference}.
Geometric placement rules alone do not account for all these effects. Hence, the NCR deployment should
be planned using site-specific channel information. Ray-tracing datasets,
such as DeepMIMO~\cite{deepmimo}, capture the spatial variation of the
propagation conditions in a given area and can, therefore, be utilized to
evaluate candidate NCR locations before deployment.

Recent studies have shown that the number, locations, and
configurations of NCRs considerably affect the coverage and user
performance~\cite{ncr_deployment_impact,ncr_mmwave_coverage}. However,
in~\cite{ncr_deployment_impact}, a few predefined NCR deployments are
compared through system-level simulations, whereas~\cite{ncr_mmwave_coverage}
provides coverage-oriented placement guidelines by using ray tracing.
Neither of these studies jointly optimizes the locations of multiple NCRs
with respect to the rates of the simultaneously served UEs.
Recently, a learning-aided framework has been proposed
in~\cite{park2026statistical} to optimize the locations and boresight
orientations of NCRs in the downlink. In~\cite{park2026statistical}, a
neural network is trained on system-level simulation data to predict the
local-mean signal-to-interference-plus-noise ratio (SINR) map for a given NCR deployment, and the deployment of
NCRs is optimized by using this
surrogate model. However, as also noted in~\cite{park2026statistical}, a
deployment optimized for the downlink is not necessarily optimal for the
uplink, where the UE transmit power is much lower and the noise amplified
by the NCRs is forwarded to the BS. Note that the uplink is usually the
bottleneck of the coverage due to the limited UE transmit power, and it
has been shown that the uplink benefits the most from the presence of
NCRs~\cite{ncr_deployment_impact}. Hence, different
from~\cite{park2026statistical}, we focus on the uplink of a multi-user
massive MIMO system with minimum mean-squared error (MMSE) combining at
the BS. Moreover, instead of
training a surrogate model, we directly evaluate the sum-rate of each
candidate deployment by using site-specific ray-traced channels, where the
amplification factor of each NCR is adapted to its output-power limit. Such a joint
placement is challenging because moving one NCR changes its channels to
the BS and the UEs, its amplification factor through the total received
power, and the multi-user interference seen by the MMSE receiver at the BS. Hence, the NCR locations are coupled.
Moreover, since site-specific channels are available only at a discrete
set of candidate locations, the resulting objective is nonconvex and
nonsmooth. Furthermore, a rate-only objective does not take into account how far apart
the NCRs are deployed. When several nearby locations have favorable
channels to the BS, it may place multiple NCRs within a few meters of each
other. Such closely spaced NCRs would receive and amplify each other's
signals, which can limit the usable amplification or even cause
instability~\cite{larsson2024_stability}. Since this inter-NCR coupling is
neglected in our rate expressions, we discourage closely spaced NCR
deployments by adding a soft separation penalty to the objective.

\subsection{Related Work}
\label{sec:related_work}

\subsubsection{Repeater-Assisted Massive MIMO and NCR Operation}

Repeaters can extend coverage by adding propagation paths. Early
analytical work characterized the
capacity scaling and coverage behavior of repeater-assisted MIMO systems in
line-of-sight (LoS) environments~\cite{tsai2010_repeater}. More recently,
repeater-assisted massive MIMO (RA-MIMO) studies have modeled many
low-complexity repeaters as amplified scatterers \cite{willhammar2025_repeater,ra_mimo_reference}. This architecture can
provide macro-diversity
benefits without requiring fronthaul and full baseband processing at
every site~\cite{willhammar2025_repeater}.

An NCR amplifies both the received UE signals and its receiver noise.
Its gain is limited by hardware and output-power constraints. Topal
\emph{et al.} studied amplification and activation control in RA-MIMO,
including fairness- and energy-oriented mechanisms under repeater output-power
constraints~\cite{ra_mimo_reference}. Interactions among simultaneously
operating repeaters can impose additional stability limits on the usable
amplification factors~\cite{larsson2024_stability}; such inter-repeater
coupling is outside the present model. The 3GPP study and related work
also discuss network control of repeater state and spatial
filtering~\cite{3gpp_ncr_standard,wen2024_shaping}. We use the
amplify-and-forward structure of these studies to evaluate NCR locations
selected before operation.

\subsubsection{Environment-Aware NCR Deployment}

NCR performance depends on the propagation environment and on both the
access and BS-facing links. System-level comparisons have found
performance differences across NCR counts, positions, and access-panel
configurations~\cite{ncr_deployment_impact}. Placement should therefore
be evaluated with the adopted amplification and configuration models.

Maps and ray tracing describe how propagation varies across candidate
sites. Sasaki \emph{et al.}
developed an NCR coverage simulator for mmWave networks that combines map
information, ray tracing, clustered channel modeling, analog beamforming,
amplified noise, and multi-hop operation~\cite{ncr_mmwave_coverage}. They
examine how obstruction, antenna configuration, height, and hop
structure affect coverage and use these results to guide initial NCR
placement. We optimize complete NCR layouts for uplink multi-user
MIMO. Each layout is evaluated using UE rates that account for
multi-user interference and linear MMSE reception.

Candidate NCR locations at similar distances from the BS can have
different LoS and non-line-of-sight (NLoS) conditions and multipath
components. Hence, site-specific channel information is needed to compare
them. The DeepMIMO dataset~\cite{deepmimo} provides ray-traced channels
for a grid of receiver locations in realistic urban scenarios. In this
paper, we use it to obtain the UE-BS and NCR-BS channels, and the grid
points with available channels define the candidate NCR locations.

A simple alternative to channel-aware deployment is geometry-based
placement, where the nodes are spread over the service area. For example,
K-means clustering~\cite{macqueen1967kmeans} places the nodes at the
centers of clusters formed by the candidate locations. Such placement is
easy to implement, but it ignores the propagation conditions, the noise
amplified by the NCRs, and the multi-user interference. Hence, we use the
K-means deployment as a benchmark in this paper.

\subsubsection{Coordinate Optimization and Spatial Separation}

Physical-coordinate optimization has also been studied for movable
antennas. Pi \emph{et al.} considered an
uplink multi-user system in which the positions of multiple BS antennas,
the receive combiners, and the UE transmit powers are jointly optimized
using a two-loop particle swarm optimization (PSO)-based
method~\cite{movable_antenna_pso}. Their
formulation imposes a minimum inter-antenna distance and uses an adaptive
penalty in its PSO fitness to handle violations. It adapts compact-array
element positions to the currently served UEs using spatial channel
variation.

Irshad \emph{et al.} proposed pre-optimized irregular arrays, where fixed
BS antenna positions are chosen for a UE-location
distribution rather than reconfigured for every instantaneous channel
realization~\cite{pia_irregular_arrays}. Their PSO approximates
the expected sum-rate by averaging over sampled UE realizations and
uses a penalty to discourage violations of minimum antenna spacing.
We also optimize a sample-average objective to select NCR locations
across an urban map before operation. Each layout changes the two-hop
channels, repeater amplification, forwarded noise, and BS interference
covariance.

PSO is a population-based search method that does not require the
gradients of the objective function~\cite{pso,shi_eberhart1998}. Hence,
it is suitable for the considered NCR deployment problem, whose objective
is nonsmooth since the channels are available only at discrete candidate
locations. Similar to the minimum-spacing penalties used for antenna
position optimization~\cite{movable_antenna_pso,pia_irregular_arrays},
we add a soft penalty to the objective to discourage closely spaced NCRs,
which would otherwise amplify each other's signals.

\subsection{Contributions}
\label{sec:contributions}

In this paper, we optimize the locations of multiple NCRs in an uplink
multi-user massive MIMO system by utilizing site-specific ray-traced
channels. The main contributions of this paper are as follows:
\begin{itemize}
    \item We formulate the multi-NCR deployment problem as the
    maximization of the average sum-rate over many UE locations and
    channel realizations. Unlike geometric placement, the formulation
    takes into account the ray-traced BS-side channels, the
    power-constrained NCR amplification, the noise amplified by the NCRs,
    and the multi-user interference under MMSE combining.

    \item We add a soft separation penalty to the objective to
    discourage closely spaced NCRs, which would otherwise amplify each
    other's signals, without imposing a hard minimum-distance constraint.

    \item We develop a PSO-based algorithm to solve the resulting
    nonconvex and nonsmooth problem, where each particle represents a
    complete NCR deployment. To avoid misranking due to random UE
    locations, the candidate deployments are compared on common sets of
    UE and channel realizations.

    \item Using the DeepMIMO Los Angeles scenario, we show that the
    proposed deployment increases the average sum-rate by up to $23\%$
    compared with the K-means deployment. Moreover, with 10 NCRs, the
    10th-percentile user rate is 12~bit/s/Hz, whereas it is 10 and
    1.3~bit/s/Hz with the K-means deployment and without NCRs,
    respectively.
\end{itemize}

The remainder of this paper is organized as follows.
Section~\ref{sec:system_model} presents the system and channel model.
Section~\ref{sec:problem} formulates the NCR deployment
problem. Section~\ref{sec:method} describes the proposed PSO-based method
and the K-means reference. Section~\ref{sec:simulation}
presents the simulation setup, and Section~\ref{sec:results} discusses the
numerical results. Section~\ref{sec:conclusion} concludes the paper.

\section{System and Channel Model}
\label{sec:system_model}

In this section, we present the considered system model, including the usage of DeepMIMO to create realistic channel coefficients.

\subsection{Network Model}

We consider the uplink of an NCR-assisted multi-user MIMO system
comprising one BS equipped with $M$ antennas, $K$ single-antenna UEs, and
$L$ single-antenna amplify-and-forward NCRs. All UEs transmit
simultaneously over the same time-frequency resources with equal power
$P$. The two-dimensional locations of UE $k$ and NCR $l$ are denoted by
$\mathbf{u}_k\in\mathbb{R}^{2}$ and
$\mathbf{p}_l=[x_l,y_l]^T\in\mathbb{R}^{2}$, respectively. The complete
NCR deployment is represented by
\begin{equation}
    \mathbf{x}
    = [x_1,y_1,\ldots,x_L,y_L]^T
    \in \mathbb{R}^{2L}.
    \label{eq:deployment_vector}
\end{equation}
The NCR coordinates are planning variables and remain fixed while the UE
locations and small-scale channel realizations vary. Following the uplink
RA-MIMO signal model in~\cite{ra_mimo_reference}, each NCR applies
idealized instantaneous amplify-and-forward processing to its received
UE signals and receiver noise. As in that model, NCR-to-NCR coupling is
neglected. We impose individual gain and output-power bounds, but do not
compute layout-dependent, coupling-aware stability
limits~\cite{larsson2024_stability}.

\subsection{Candidate Locations}

Let $\mathcal{G}=\{\mathbf{q}_1,\ldots,\mathbf{q}_N\}$ denote the set of $N$ receiver
grid points associated with the selected BS in the DeepMIMO
scenario~\cite{deepmimo}. Since a ray-traced channel is not available at
every geographical point, we define the set of candidate locations as
\begin{equation}
    \mathcal{V}
    = \left\{\mathbf{q}_n\in\mathcal{G}:
    \left\|\mathbf{h}_{\mathrm{DM}}(\mathbf{q}_n)\right\|_2>0\right\},
    \label{eq:valid_grid}
\end{equation}
where $\mathbf{h}_{\mathrm{DM}}(\mathbf{q}_n)\in\mathbb{C}^{M}$ is the
channel between the active BS and grid point $\mathbf{q}_n$. Thus,
$\mathcal{V}$ contains the LoS and NLoS grid points for which the dataset
provides a nonzero channel; points with no available ray-tracing channel
are excluded.

Since NCR deployment is a long-term decision, the proposed method considers different UE locations by sampling from the possible UE locations set. For each sample, $K$ distinct UE locations are drawn uniformly
without replacement from $\mathcal{V}$. Since the ray-traced channels are available only at the candidate
locations, each NCR is deployed at a candidate location and different NCRs
are deployed at different candidate locations. We denote the location of
NCR $l$ by $\widehat{\mathbf{p}}_l\in\mathcal{V}$, which is obtained from
its coordinates $\mathbf{p}_l$ as described in Section~\ref{sec:problem}.

\subsection{Hybrid Propagation Model}

The UE-BS and NCR-BS channels are taken from the DeepMIMO dataset and are given by
\begin{align}
    \mathbf{h}_{0,k}
    &= \mathbf{h}_{\mathrm{DM}}(\mathbf{u}_k)
    \in\mathbb{C}^{M},
    \label{eq:direct_channel}\\
    \mathbf{g}_l
    &= \mathbf{h}_{\mathrm{DM}}(\widehat{\mathbf{p}}_l)
    \in\mathbb{C}^{M}.
    \label{eq:ncr_bs_channel}
\end{align}
Since the dataset provides only the channels between the BS and the grid
locations, the UE-NCR channels are modeled statistically by using
distance-dependent path loss and Rayleigh fading, which represents
scattering-dominated propagation. For the UE-NCR link, let $h_{l,k}\in\mathbb{C}$ denote the channel coefficient between UE $k$ and NCR $l$. Its three-dimensional
distance is
\begin{equation}
    d_{l,k}
    = \sqrt{
    \|\widehat{\mathbf{p}}_l-\mathbf{u}_k\|_2^2
    +(h_{\mathrm{NCR}}-h_{\mathrm{UE}})^2},
    \label{eq:access_distance}
\end{equation}
where $h_{\mathrm{NCR}}$ and $h_{\mathrm{UE}}$ denote the antenna heights
of the NCRs and UEs, respectively.
For the UE-NCR channels, we adopt the LoS path-loss model of the 3GPP
urban macro (UMa) scenario~\cite{3gpp38901} for all links, i.e., no
random LoS/NLoS state is generated. In particular, we use the path-loss
expression that holds below the breakpoint distance, since the UE-NCR
distances in the considered area are short. The resulting
large-scale channel gain in decibels is
\begin{equation}
    \beta_{l,k}^{\mathrm{dB}}
    = -28-20\log_{10}(f_c)-22\log_{10}(d_{l,k}),
    \label{eq:access_path_gain}
\end{equation}
where $f_c$ is expressed in GHz and $d_{l,k}$ in meters. Defining
$\beta_{l,k}=10^{\beta_{l,k}^{\mathrm{dB}}/10}$, the UE-NCR channel is
\begin{equation}
    h_{l,k}=\sqrt{\beta_{l,k}}\,z_{l,k},
    \qquad
    z_{l,k}\sim\mathcal{CN}(0,1).
    \label{eq:access_channel}
\end{equation}

The resulting hybrid model combines site-specific BS-side
channels with a statistical UE-NCR access link.

\subsection{NCR Amplification and Uplink Signal Model}

Let $s_k$ be the unit-power symbol transmitted by UE $k$, i.e.,
$\mathbb{E}\{|s_k|^2\}=1$. The baseband signal received by NCR $l$ is
\begin{equation}
    r_l
    = \sum_{i=1}^{K}\sqrt{P}\,h_{l,i}s_i+n_l,
    \label{eq:ncr_received_signal}
\end{equation}
where $n_l\sim\mathcal{CN}(0,\sigma_r^2)$ is the receiver noise at NCR $l$.
The NCR forwards $\alpha_l r_l$, where $\alpha_l\geq0$ is its amplification
coefficient. Each NCR has two hardware limitations: its amplification
coefficient cannot exceed the maximum value $\alpha_{\mathrm{cap}}$, which is
determined by the amplifier gain, and its output power cannot exceed the
maximum value $P_{\mathrm{NCR}}^{\max}$. We select $\alpha_l$ as the largest
amplification coefficient satisfying both limitations, which is given by
\begin{equation}
    \alpha_l
    = \min\left\{
    \alpha_{\mathrm{cap}},
    \sqrt{\frac{P_{\mathrm{NCR}}^{\max}}
    {P\sum_{i=1}^{K}|h_{l,i}|^2+\sigma_r^2}}
    \right\}.
    \label{eq:ncr_amplification}
\end{equation}
It follows directly that
\begin{equation}
    \alpha_l^2
    \left(P\sum_{i=1}^{K}|h_{l,i}|^2+\sigma_r^2\right)
    \leq P_{\mathrm{NCR}}^{\max}.
    \label{eq:ncr_output_constraint}
\end{equation}
For every candidate layout and channel realization, the amplification
coefficients are computed from~\eqref{eq:ncr_amplification}, while the
deployment algorithm optimizes the NCR coordinates.

The signal received at the BS is
\begin{align}
    \mathbf{y}
    ={}& \sum_{i=1}^{K}\sqrt{P}
    \left(\mathbf{h}_{0,i}
    +\sum_{l=1}^{L}\alpha_l h_{l,i}\mathbf{g}_l\right)s_i
    \nonumber\\
    &+\sum_{l=1}^{L}\alpha_l\mathbf{g}_l n_l
    +\mathbf{n}_{\mathrm{BS}},
    \label{eq:bs_received_signal}
\end{align}
where
$\mathbf{n}_{\mathrm{BS}}\sim
\mathcal{CN}(\mathbf{0},\sigma_{\mathrm{BS}}^2\mathbf{I}_M)$ is the
receiver noise at the BS.
Accordingly, the effective channel of UE $k$ is
\begin{equation}
    \mathbf{z}_k
    = \mathbf{h}_{0,k}
    +\sum_{l=1}^{L}\alpha_l h_{l,k}\mathbf{g}_l.
    \label{eq:effective_channel}
\end{equation}
For a compact representation, define
\begin{equation}
    \widetilde{\mathbf{H}}_k
    = [h_{1,k}\mathbf{g}_1,\ldots,
    h_{L,k}\mathbf{g}_L,\mathbf{h}_{0,k}]
    \label{eq:composite_channel_matrix}
\end{equation}
and
$\boldsymbol{\alpha}=[\alpha_1,\ldots,\alpha_L,1]^T$; then
$\mathbf{z}_k=\widetilde{\mathbf{H}}_k\boldsymbol{\alpha}$. The final
entry of $\boldsymbol{\alpha}$ represents the unamplified direct path.

\subsection{Linear Combining, SINR, and Achievable Rate}

We assume perfect channel knowledge at the BS and employ linear MMSE
combining. For UE $k$, the interference-plus-noise covariance matrix is
\begin{equation}
    \mathbf{C}_k
    = \sum_{\substack{i=1\\i\neq k}}^{K}
    P\mathbf{z}_i\mathbf{z}_i^H
    +\sigma_r^2\sum_{l=1}^{L}
    \alpha_l^2\mathbf{g}_l\mathbf{g}_l^H
    +\sigma_{\mathrm{BS}}^2\mathbf{I}_M.
    \label{eq:interference_noise_covariance}
\end{equation}
The second term in~\eqref{eq:interference_noise_covariance} explicitly
accounts for noise received, amplified, and forwarded by the NCRs. The MMSE
combining vector of UE $k$ is proportional to
$\mathbf{C}_k^{-1}\mathbf{z}_k$, which is the optimal linear combiner
that maximizes the SINR of UE $k$~\cite{demir2021_cellfree_book}. The
resulting maximum SINR is
\begin{equation}
    \gamma_k
    = P\mathbf{z}_k^H\mathbf{C}_k^{-1}\mathbf{z}_k.
    \label{eq:user_sinr}
\end{equation}
The achievable spectral efficiency of UE $k$ and the sum-rate for one
realization $\omega$, comprising the UE locations and access-link fading,
are
\begin{align}
    R_k(\mathbf{x};\omega)
    &= \log_2(1+\gamma_k),
    \label{eq:user_rate}\\
    R_{\Sigma}(\mathbf{x};\omega)
    &= \sum_{k=1}^{K}R_k(\mathbf{x};\omega).
    \label{eq:sum_rate}
\end{align}
These are conditional spectral efficiencies under perfect BS channel
knowledge for the sampled subcarrier; no training or control overhead is
subtracted.
The dependence on $\mathbf{x}$ enters through the projected NCR
coordinates, both hops of every NCR-assisted path, the amplification
coefficients, and the forwarded-noise covariance. The next section
defines the sample-average sum-rate utility and a separation penalty
based on projected NCR distances.

\section{Problem Formulation}
\label{sec:problem}

We maximize the sample-average sum-rate and penalize NCR pairs whose
projected separation falls below $d_{\min}$.

\subsection{Sample-Average Sum-Rate Utility}

The deployment is optimized for a collection of UE and channel
realizations rather than for a single instantaneous network state. Let
$\omega_q$ denote realization $q$, including the set of UE locations and
the associated UE-NCR small-scale fading coefficients. For a candidate
deployment $\mathbf{x}$, the continuous NCR coordinates are first
assigned distinct candidate locations in the order $l=1,\ldots,L$ by the
sequential nearest-available rule
\begin{align}
    \mathcal{V}_1 &= \mathcal{V}, \nonumber\\
    \widehat{\mathbf{p}}_l
    &= \underset{\mathbf{q}\in\mathcal{V}_l}{\arg\min}\,
       \|\mathbf{p}_l-\mathbf{q}\|_2,
       \qquad l=1,\ldots,L,\label{eq:valid_projection}\\
    \mathcal{V}_{l+1}
    &= \mathcal{V}_l\setminus\{\widehat{\mathbf{p}}_l\},
       \nonumber
\end{align}
i.e., each NCR is moved to the nearest candidate location that is not
already occupied by another NCR. Define the resulting evaluated deployment
as
\begin{equation}
    \widehat{\mathbf{x}}
    =
    [\widehat{\mathbf{p}}_1^T,\ldots,
    \widehat{\mathbf{p}}_L^T]^T.
    \label{eq:projected_deployment_vector}
\end{equation}
For realization $\omega_q$, the sum-rate
$R_{\Sigma}(\widehat{\mathbf{x}};\omega_q)$ is computed using
\eqref{eq:sum_rate}, including the direct paths, NCR-assisted paths,
multi-user interference, and forwarded NCR noise.

Given a set of $Q$ realizations
$\mathcal{S}_Q=\{\omega_1,\ldots,\omega_Q\}$, the communication utility is
the sample-average sum-rate
\begin{equation}
    J_Q(\mathbf{x})
    =
    \frac{1}{Q}
    \sum_{q=1}^{Q}
    R_{\Sigma}(\widehat{\mathbf{x}};\omega_q).
    \label{eq:sample_average_utility}
\end{equation}
We optimize the sample average to select a fixed deployment across
multiple UE and channel conditions. 
In the proposed method, the final deployment is selected based on its
sample-average sum-rate over a fixed set of realizations, as described
in Section~\ref{sec:method}.

\subsection{Normalized Soft Separation Penalty}

Maximizing~\eqref{eq:sample_average_utility} alone can place several NCRs
in a small region when the corresponding ray-traced BS-side channels are
particularly favorable. Such clustering improves the considered
objective partly because our rate expressions neglect the interaction
between the NCRs. In practice, closely spaced NCRs receive and amplify
each other's signals, which limits their usable amplification or can
even cause instability~\cite{larsson2024_stability}. Hence, the gain of
co-located NCRs can be considerably smaller than the one predicted by our
model. On the other hand, deploying several NCRs at the same site can
reduce the rental and cabling costs. To balance these aspects, we
introduce a preferred minimum separation $d_{\min}>0$ between NCRs and
penalize the deployments that violate it in a soft manner, rather than
imposing a hard constraint.

For each NCR pair $(i,j)$, define the distance deficit
\begin{equation}
    \delta_{i,j}(\mathbf{x})
    =
    \left[
    d_{\min}
    -
    \left\|
    \widehat{\mathbf{p}}_i-\widehat{\mathbf{p}}_j
    \right\|_2
    \right]^+,
    \qquad
    [a]^+\triangleq\max(0,a).
    \label{eq:pairwise_distance_deficit}
\end{equation}
The deficit is zero when a pair is separated by at least $d_{\min}$ and
increases linearly as the separation falls below this preferred value.
The distances in~\eqref{eq:pairwise_distance_deficit} are evaluated after the projection onto the candidate locations so that the regularizer describes the same NCR
locations used in the channel and rate calculations.

For $L\geq2$, the number of distinct NCR pairs is $\binom{L}{2}$. Directly
summing the deficits would make the penalty scale with the deployment
cardinality. To maintain a comparable regularization scale for different
values of $L$, we use the pair-mean penalty
\begin{equation}
    \Phi(\mathbf{x})
    =
    \frac{1}{\binom{L}{2}}
    \sum_{1\leq i<j\leq L}
    \delta_{i,j}(\mathbf{x}).
    \label{eq:normalized_separation_penalty}
\end{equation}
Note that the sum-rate and the achievable separation also change with
$L$. Hence, the same $\lambda$ does not necessarily result in the same
trade-off between the sum-rate and the NCR separation for different
values of $L$.
The penalized fitness is then
\begin{equation}
    F_Q(\mathbf{x})
    =
    J_Q(\mathbf{x})
    -
    \lambda\Phi(\mathbf{x}),
    \qquad \lambda\geq0,
    \label{eq:penalized_fitness}
\end{equation}
where $\lambda$ controls the trade-off between sum-rate and spatial
separation. The numerical study uses $d_{\min}=20$\,m and
$\lambda=3.6$; because $\Phi$ is measured in meters, $\lambda$ has
units of bit/s/Hz per meter. The penalty affects deployment selection;
the reported check-set sum-rates do not subtract it. Since
$\Phi(\mathbf{x})$ is a mean distance deficit rather than a feasibility
indicator, \eqref{eq:penalized_fitness} constitutes a
soft regularizer. Thus, a sub-$d_{\min}$ pair remains admissible when its
rate benefit outweighs the associated penalty; the formulation does not
impose a hard minimum-distance guarantee.

\subsection{Optimization Problem}

Let
$\mathcal{A}=[x_{\min},x_{\max}]\times[y_{\min},y_{\max}]$
denote the rectangular search region. The NCR deployment problem is
\begin{subequations}
\label{eq:ncr_placement_problem}
\begin{align}
    \underset{\mathbf{x}\in\mathbb{R}^{2L}}{\operatorname{maximize}}
    \quad&
    F_Q(\mathbf{x})
    \label{eq:ncr_placement_objective}\\
    \operatorname{subject\ to}\quad
    &x_{\min}\leq x_l\leq x_{\max},
    &&l=1,\ldots,L,
    \label{eq:ncr_x_bounds}\\
    &y_{\min}\leq y_l\leq y_{\max},
    &&l=1,\ldots,L.
    \label{eq:ncr_y_bounds}
\end{align}
\end{subequations}
The box constraints restrict the continuous search to the scenario
boundaries, whereas~\eqref{eq:valid_projection} determines the distinct
grid points at which the candidate NCRs are evaluated. No hard pairwise
spacing constraint is added; deployment separation is handled solely
through~\eqref{eq:normalized_separation_penalty}.

The evaluated deployments lie in the finite set of layouts of distinct candidate locations, although the PSO generates proposals using continuous
coordinates. For a fixed realization set, both the rate and the
separation penalty are constant for continuous proposals that map to
the same projected layout. The fitness can change at projection
boundaries. Each fitness evaluation involves ray-traced
channels, realization-dependent NCR gains, amplified-noise covariances,
and multi-user SINR calculations. Hence, the objective is piecewise constant with respect to the NCR
coordinates, i.e., its gradient is zero almost everywhere and undefined
at the projection boundaries. Therefore, gradient-based methods cannot be
applied, which motivates the derivative-free PSO-based method described
in Section~\ref{sec:method}.

The placement variables and PSO updates remain the same if the access-channel
generator is changed.

\section{Proposed PSO-Based Deployment Method}
\label{sec:method}

In this section, we describe the proposed PSO-based method to solve the
NCR deployment problem in~\eqref{eq:ncr_placement_problem}. In particular,
we explain how the particles are initialized and updated, how they are
compared under random UE locations, and how the final deployment is
selected.

\subsection{Particle Representation and Initialization}

PSO~\cite{pso,shi_eberhart1998} is a population-based search method,
where each candidate solution is called a particle. Let $N_{\mathrm{p}}$
denote the number of particles and $T_{\max}$ denote the maximum number of
iterations. Particle $n$ at iteration $t$ represents a complete deployment
of $L$ NCRs as
\begin{equation}
    \mathbf{x}_n^{(t)}
    =
    \left[x_{n,1}^{(t)},y_{n,1}^{(t)},\ldots,
    x_{n,L}^{(t)},y_{n,L}^{(t)}\right]^T
    \in\mathbb{R}^{2L}.
    \label{eq:pso_particle}
\end{equation}
The velocity of particle $n$ at iteration $t$ is denoted by
$\mathbf{v}_n^{(t)}\in\mathbb{R}^{2L}$, whose entries are ordered in the
same way.

To start the search from a deployment that covers the area, we initialize
one particle by using K-means clustering of the candidate
locations~\cite{macqueen1967kmeans,lloyd1982}. For the cluster
centers $\mathbf{c}_1,\ldots,\mathbf{c}_L\in\mathbb{R}^2$, the geometric
distortion is
\begin{equation}
    J_{\mathrm{KM}}(\mathbf{c}_1,\ldots,\mathbf{c}_L)
    =
    \sum_{\mathbf{q}\in\mathcal{V}}
    \min_{1\leq l\leq L}
    \|\mathbf{q}-\mathbf{c}_l\|_2^2.
    \label{eq:kmeans_distortion}
\end{equation}
We obtain the cluster centers by using Lloyd's
algorithm~\cite{lloyd1982}, which iteratively assigns each candidate
location to its nearest center and then moves each center to the mean of
the candidate locations assigned to it. To spread the initial centers
over the area, the first center is selected from $\mathcal{V}$, and each
of the remaining centers is selected as the candidate location that is
farthest from the already selected centers.
The obtained centers are moved to distinct candidate locations by
using~\eqref{eq:valid_projection}. The resulting deployment is used both
as the K-means benchmark and as the first PSO particle. Note that it is
obtained without using the channels, i.e., the fitness
in~\eqref{eq:penalized_fitness} is not used. The remaining particles are
initialized randomly within the search region as
\begin{equation}
    \mathbf{x}_n^{(0)}
    =
    \mathbf{x}_{\min}
    +
    \mathbf{r}_n\odot
    (\mathbf{x}_{\max}-\mathbf{x}_{\min}),
    \qquad n=2,\ldots,N_{\mathrm{p}},
    \label{eq:pso_random_initialization}
\end{equation}
where the entries of $\mathbf{r}_n$ are independently and uniformly
distributed over $[0,1]$, and $\odot$ denotes element-wise
multiplication. All initial velocities are set to zero.

Each initialized or updated particle is projected onto distinct candidate
locations by using~\eqref{eq:valid_projection} before it is evaluated.
Hence, two NCRs cannot be deployed at the same location, and each NCR is
deployed at a location for which a ray-traced channel is available.

\subsection{Particle and Velocity Updates}

Let $\mathbf{p}_n^{(t)}$ denote the best position found by particle $n$
until iteration $t$, which is called its personal best, and let
$\mathbf{s}^{(t)}$ denote the best position found by the swarm, which is
called the swarm guide. The velocity of particle $n$ is updated as
\begin{align}
    \mathbf{v}_n^{(t+1)}
    ={}&
    w^{(t)}\mathbf{v}_n^{(t)}
    +c_1\mathbf{r}_{1,n}^{(t)}\odot
    \left(\mathbf{p}_n^{(t)}-\mathbf{x}_n^{(t)}\right)
    \nonumber\\
    &+
    c_2\mathbf{r}_{2,n}^{(t)}\odot
    \left(\mathbf{s}^{(t)}-\mathbf{x}_n^{(t)}\right),
    \label{eq:pso_velocity_update}
\end{align}
where $\mathbf{r}_{1,n}^{(t)}$ and $\mathbf{r}_{2,n}^{(t)}$ contain
independent uniform random variables on $[0,1]$, and $c_1$ and $c_2$ are
the cognitive and social acceleration coefficients, respectively. Then,
the new continuous position of the particle is
\begin{equation}
    \mathbf{x}_{n,\mathrm{trial}}^{(t+1)}
    =
    \mathbf{x}_n^{(t)}
    +
    \mathbf{v}_n^{(t+1)}.
    \label{eq:pso_position_update}
\end{equation}
If a coordinate is outside the search region, it is clipped to the
corresponding boundary. Then, the deployment is projected onto distinct
candidate locations by using~\eqref{eq:valid_projection}, and the
resulting position $\mathbf{x}_n^{(t+1)}$ is used both in the fitness
evaluation and in the next velocity update.

The inertia weight $w^{(t)}$ decreases linearly from $w_{\max}$ to
$w_{\min}$ as
\begin{equation}
    w^{(t)}
    =
    w_{\max}
    -
    (w_{\max}-w_{\min})
    \frac{t-1}{T_{\max}-1},
    \qquad t=1,\ldots,T_{\max}.
    \label{eq:inertia_schedule}
\end{equation}
\subsection{Common-Batch Personal-Best Updates}

The fitness in~\eqref{eq:penalized_fitness} is computed by averaging
over a finite number of UE and channel realizations. If the current
position of a particle and its personal best are evaluated over different
random realizations, the personal best can be updated only because of the
randomness of the realizations, although the new deployment is not
better. To prevent this, we evaluate both positions over the same set of
realizations at every iteration.

Let $\mathcal{S}_{\mathrm{d}}$ denote a fixed set of realizations, which
we call the design set, and let $\mathcal{S}_{\mathrm{b}}^{(t)}$ denote a
new set of realizations generated at iteration $t$, which we call the
dynamic batch. The set of realizations used at iteration $t$ is
\begin{equation}
    \mathcal{S}^{(t)}
    =
    \mathcal{S}_{\mathrm{d}}
    \cup
    \mathcal{S}_{\mathrm{b}}^{(t)}.
    \label{eq:common_batch}
\end{equation}
After the position update, both $\mathbf{x}_n^{(t+1)}$ and
$\mathbf{p}_n^{(t)}$ are evaluated by using~\eqref{eq:penalized_fitness} over
$\mathcal{S}^{(t)}$, and the personal best is updated as
\begin{equation}
    \mathbf{p}_n^{(t+1)}
    =
    \begin{cases}
        \mathbf{x}_n^{(t+1)},&
        F_{\mathcal{S}^{(t)}}(\mathbf{x}_n^{(t+1)})
        >
        F_{\mathcal{S}^{(t)}}(\mathbf{p}_n^{(t)}),\\
        \mathbf{p}_n^{(t)},&\text{otherwise}.
    \end{cases}
    \label{eq:common_batch_pbest}
\end{equation}
Then, the personal best with the largest fitness over
$\mathcal{S}^{(t)}$ is selected as the swarm guide $\mathbf{s}^{(t+1)}$.
Note that the personal best is re-evaluated over $\mathcal{S}^{(t)}$ at
every iteration, i.e., its fitness is not taken from an earlier
iteration. Hence, at each iteration, the current position and the
personal best of a particle are compared over the same realizations in
$\mathcal{S}^{(t)}$, while $\mathcal{S}^{(t)}$ changes over the
iterations thanks to the dynamic batches. In this way, the swarm is
exposed to different UE and channel realizations during the search.

\subsection{Selection of the Final Deployment}

Since the dynamic batch changes at every iteration, the fitness values
obtained at different iterations cannot be compared directly. Hence, we
keep track of the best deployment found so far, denoted by
$\mathbf{g}^{(t)}$, by using only the fitness over the fixed design set
$\mathcal{S}_{\mathrm{d}}$, which is already computed as a part of the
evaluation over $\mathcal{S}^{(t)}$. This deployment, which we call the
archived deployment, is updated as
\begin{equation}
    \mathbf{g}^{(t+1)}
    =
    \underset{\mathbf{x}\in
    \{\mathbf{g}^{(t)}\}\cup\mathcal{C}^{(t)}}{\arg\max}
    \;
    F_{\mathcal{S}_{\mathrm{d}}}(\mathbf{x}),
    \label{eq:stable_archive}
\end{equation}
where $\mathcal{C}^{(t)}$ contains the current positions and the personal
bests of all particles at iteration $t$. Hence, the fitness of the
archived deployment is nondecreasing over the iterations. At the end of
the algorithm, the archived deployment $\mathbf{g}^{(T_{\max})}$ is
selected as the final deployment.

Finally, the PSO deployment, the K-means deployment, and the case without
NCRs are evaluated over another set of realizations,
$\mathcal{S}_{\mathrm{c}}$, which we call the check set. The check set is
independent of the design set and the dynamic batches, and it is used only
to report the results in Section~\ref{sec:results}.

\subsection{Algorithm Summary}

The proposed PSO-based NCR deployment method is summarized in
Algorithm~\ref{alg:pso_ncr}.

\begin{algorithm}[!t]
\caption{PSO-Based NCR Deployment}
\label{alg:pso_ncr}
\begin{algorithmic}[1]
\STATE Generate the fixed design set $\mathcal{S}_{\mathrm{d}}$.
\STATE Construct the K-means reference deployment.
\STATE Initialize the swarm and set particle 1 to the K-means layout.
\STATE Project all particles and initialize their velocities to zero.
\STATE Evaluate the initial swarm on $\mathcal{S}_{\mathrm{d}}$.
\STATE Initialize the personal bests, the swarm guide, and the archived deployment.
\FOR{$t=1,\ldots,T_{\max}$}
    \STATE Compute the inertia weight $w^{(t)}$.
    \STATE Generate $\mathcal{S}_{\mathrm{b}}^{(t)}$ and form
    $\mathcal{S}^{(t)}$ using~\eqref{eq:common_batch}.
    \FOR{each particle $n$}
        \STATE Update $\mathbf{v}_n^{(t+1)}$ and
        $\mathbf{x}_{n,\mathrm{trial}}^{(t+1)}$ using
        \eqref{eq:pso_velocity_update}-\eqref{eq:pso_position_update}.
        \STATE Clip the coordinates and project
        $\mathbf{x}_n^{(t+1)}$ on distinct candidate locations.
    \ENDFOR
    \STATE Evaluate the current positions and the personal bests on
    $\mathcal{S}^{(t)}$.
    \STATE Update the personal bests by using~\eqref{eq:common_batch_pbest}.
    \STATE Select the swarm guide $\mathbf{s}^{(t+1)}$.
    \STATE Update the archived deployment by using~\eqref{eq:stable_archive}.
\ENDFOR
\STATE Select the archived deployment $\mathbf{g}^{(T_{\max})}$.
\STATE Evaluate PSO, K-means, and no-NCR layouts on
$\mathcal{S}_{\mathrm{c}}$.
\end{algorithmic}
\end{algorithm}

\section{Simulation Setup and Evaluation Protocol}
\label{sec:simulation}

In this section, we describe the simulation setup, the considered
benchmarks, and the performance metrics.

\subsection{DeepMIMO Scenario and Propagation Settings}

\begin{figure*}[!t]
    \centering
    \includegraphics[width=0.6\textwidth,height=0.66\textheight,keepaspectratio]{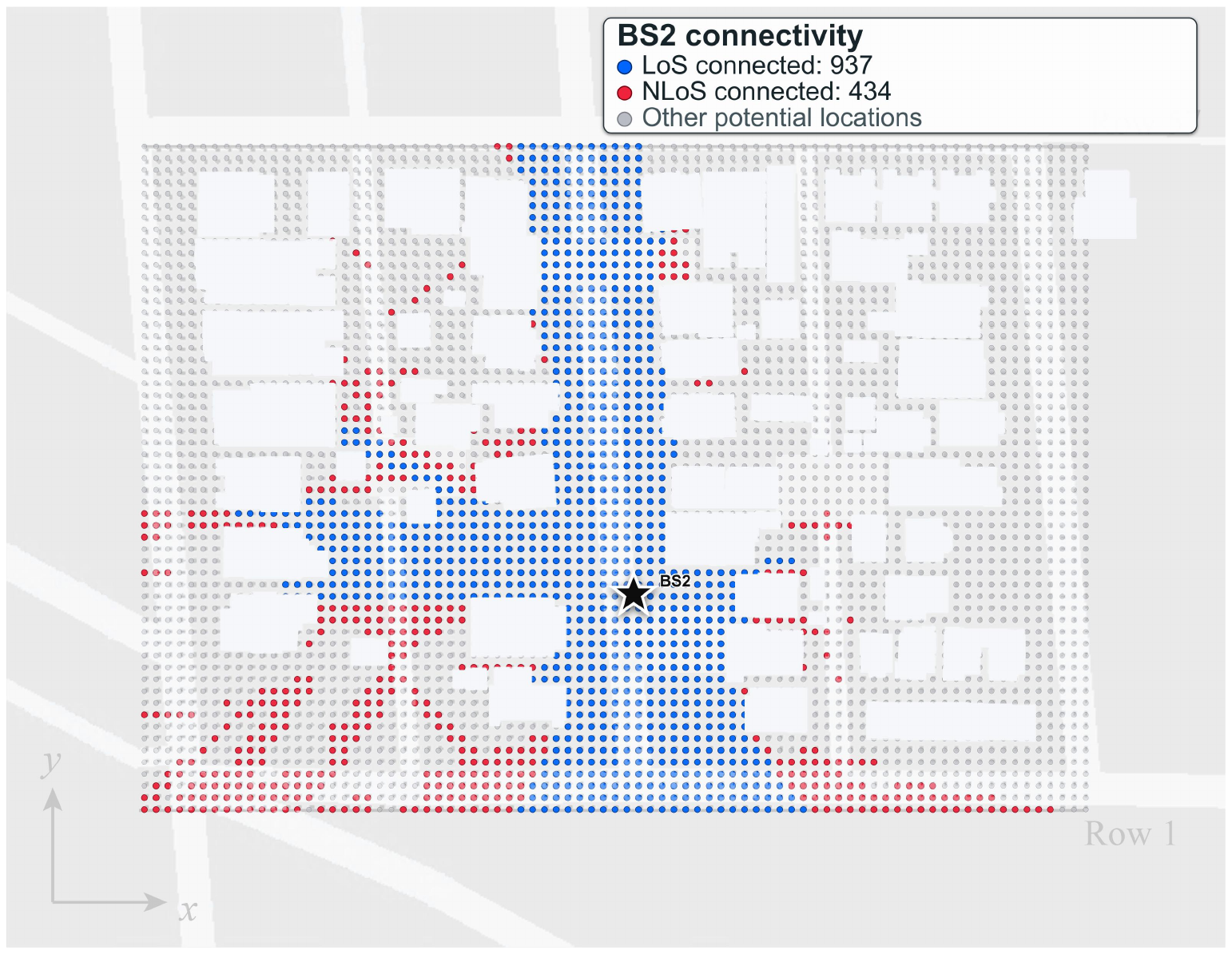}
    \caption{LoS and NLoS conditions of the grid points with respect to BS~2
    in the DeepMIMO Los Angeles scenario. The figure shows a larger area
    than the one considered in the simulations, and the paths outside the
    field of view of the BS array are not yet discarded.}
    \label{fig:bs2_los_nlos_context}
\end{figure*}

Fig.~\ref{fig:bs2_los_nlos_context} shows the LoS and NLoS conditions of
the grid points with respect to BS~2 in the DeepMIMO Los Angeles scenario.
The blue and red markers show the grid points with LoS and NLoS channels,
respectively, while the gray markers show the grid points without a
channel to BS~2, which are not included in the candidate locations. 

We consider the \texttt{city\_1\_losangeles} DeepMIMO ray-tracing
scenario~\cite{deepmimo}, where BS~2 is the serving BS. The considered
area contains 3564 grid points, 783 of which have a nonzero channel to
BS~2 and, hence, constitute the set of candidate locations $\mathcal{V}$
in~\eqref{eq:valid_grid}. Among these candidate locations, 193 and 590
have LoS and NLoS channels, respectively. Both the UE locations and the
NCR locations are selected from this set. Note that Fig.~\ref{fig:bs2_los_nlos_context} shows a larger area than
the considered one, and it is obtained before the paths outside the field
of view of the BS array are discarded. Hence, some of the blue and red
grid points in Fig.~\ref{fig:bs2_los_nlos_context} do not have a nonzero
channel to BS~2 in our simulations and, thus, are not candidate
locations. We consider only BS~2, and the other BSs of the scenario are
not used.

The channels are generated for 512 subcarriers, and we use the channels
of a single subcarrier. Hence, the reported rates are not averaged over
frequency. The noise power is computed for a bandwidth of 20\,MHz. The
remaining simulation parameters are given in
Table~\ref{tab:system_params}.

The DeepMIMO receiver grid has a spacing of 2\,m, and the ray-traced
channel of a grid point is used as a proxy for the NCR-BS channel of an
NCR deployed at that point at a height of 15\,m. Note that a candidate
location is a grid point with an available channel in the dataset and
not necessarily a physically installable site. In the projection
in~\eqref{eq:valid_projection}, if two or more candidate locations are at
the same distance to an NCR, the one that comes first in the list of
candidate locations is selected. Both the NCR and BS receivers have the same bandwidth
and noise figure, i.e., $\sigma_r^2=\sigma_{\mathrm{BS}}^2$. Finally, a
small trace-scaled diagonal loading is applied to the covariance matrix in
the MMSE combining for numerical stability.

The UE-NCR channels are generated by using~\eqref{eq:access_path_gain}
and~\eqref{eq:access_channel} with the UE and NCR heights in
Table~\ref{tab:system_params}. Note that the above LoS and NLoS
conditions are valid only for the channels to the BS.

\begin{table}[!t]
\caption{System and Channel Parameters}
\label{tab:system_params}
\centering
\small
\begin{tabular}{p{0.57\columnwidth}p{0.30\columnwidth}}
\hline
Parameter & Value\\
\hline
DeepMIMO scenario & \texttt{city\_1\_losangeles}\\
Serving BS & BS~2\\
BS location & $(3.58,-25.26)$\,m\\
Map boundaries & $[-100.37,99.63]$\,m $\times$ $[-71.00,36.50]$\,m\\
Generated grid points / candidate locations & 3564 / 783\\
LoS / NLoS candidate locations & 193 / 590\\
Receiver rows / row subsampling & 1-44 / 1\\
UE-grid subsampling & 1\\
BS antennas, $M$ & 64\\
DeepMIMO BS array shape & $[1,64]$\\
Element spacing & $0.5\lambda_c$\\
BS antenna elements & Isotropic\\
BS field of view & $180^\circ\times180^\circ$\\
BS array rotation & $[0,-45,0]^\circ$\\
DeepMIMO receive filter & Enabled\\
Carrier frequency, $f_c$ & 3.5\,GHz\\
Channel/rate bandwidth & 20\,MHz\\
Maximum ray-tracing paths & 25\\
OFDM / sampled subcarriers & 512 / 1\\
DeepMIMO channel scaling & Native output, scale 1\\
BS / receiver-grid height & 6\,m / 2\,m\\
Statistical UE / NCR height & 1.5\,m / 15\,m\\
UE-NCR small-scale fading & Rayleigh\\
UE transmit power, $P$ & 20\,dBm\\
Noise figure & 5\,dB\\
NCR maximum output power & 38\,dBm\\
NCR gain cap, $\alpha_{\mathrm{cap}}$ & $10^{58/10}$\\
\hline
\end{tabular}
\end{table}

The maximum amplification coefficient is
$\alpha_{\mathrm{cap}}=10^{58/10}$ for all the considered numbers of NCRs.

\subsection{UE Realizations}

In each realization, the locations of $K=8$ UEs are selected uniformly at
random from the 783 candidate locations without replacement. Then, the
UE-BS and NCR-BS channels are obtained from the DeepMIMO dataset, while
the UE-NCR channels are generated randomly as described in
Section~\ref{sec:system_model}. We select a sufficiently high number of
UEs to represent a peak-load scenario, i.e., $K=8$ UEs are served by
$M=64$ BS antennas, which is a typical massive MIMO setup where the number
of BS antennas is much larger than the number of UEs. Note that the
average sum-rate is maximized and the UE locations are selected uniformly
from the candidate locations. Hence, the proposed deployment is not
expected to change considerably for a smaller or larger number of UEs.

For each number of NCRs $L\in\{4,\ldots,10\}$, the design set contains
120 realizations, and a dynamic batch of 25 realizations is generated at
every iteration. Hence, the current positions and the personal bests are
compared over 145 realizations at each iteration, while the archived
deployment is selected based on the 120 realizations of the design set.

All the considered deployments are evaluated over a check set of 250
realizations, which are not used in the optimization. For a given number
of NCRs, all the deployments are evaluated over the same UE locations and
UE-NCR channel realizations for a fair comparison. Note that we consider a
single PSO run for each $L$, and the variation over independent PSO runs
is not studied.

\subsection{PSO Parameters and Benchmarks}

We use $N_{\mathrm{p}}=30$ particles and $T_{\max}=200$ iterations. The
inertia weight decreases linearly from 0.9 to 0.4, and the acceleration
coefficients are $c_1=c_2=2$. As described in Section~\ref{sec:method},
one particle is initialized by the K-means deployment, while the
remaining particles are initialized randomly.

In the fitness in~\eqref{eq:penalized_fitness}, the preferred minimum
separation is $d_{\min}=20$\,m and the penalty weight is $\lambda=3.6$.
The penalty weight is selected empirically and used for all the
considered numbers of NCRs. Note that the penalty is used only to select
the deployment, and the reported sum-rates do not include it. The
optimization parameters are summarized in
Table~\ref{tab:optimization_params}.

\begin{table}[!t]
\caption{Optimization and Evaluation Parameters}
\label{tab:optimization_params}
\centering
\small
\begin{tabular}{p{0.57\columnwidth}p{0.30\columnwidth}}
\hline
Parameter & Value\\
\hline
UEs per realization, $K$ & 8\\
NCR counts, $L$ & $4$-$10$\\
Objective & Mean sum-rate\\
Preferred separation, $d_{\min}$ & 20 m\\
Penalty weight, $\lambda$ & 3.6\\
Penalty aggregation & Pair mean\\
PSO particles, $N_{\mathrm{p}}$ & 30\\
PSO iterations, $T_{\max}$ & 200\\
Inertia weight & $0.9\rightarrow0.4$\\
Acceleration coefficients & $c_1=c_2=2$\\
Design realizations & 120\\
Dynamic realizations/iteration & 25\\
Independent check realizations & 250\\
K-means initialization & Farthest-first (single run)\\
\hline
\end{tabular}
\end{table}

We compare the following three cases:
\begin{enumerate}
    \item \emph{PSO} is the proposed method with
    $d_{\min}=20$\,m and $\lambda=3.6$;
    \item \emph{K-means} is the geometric benchmark that does not use the
    channels, where the cluster centers of the candidate locations are
    moved to distinct candidate locations; and
    \item \emph{No NCR} is the conventional multi-user massive MIMO system without
    NCRs, i.e., all the amplification coefficients are zero.
\end{enumerate}

\subsection{Performance and Deployment Metrics}

We report the average sum-rate over the 250 realizations of the check
set. Moreover, to evaluate the performance of the most unfortunate UEs,
we consider the cumulative distribution function (CDF) of the UE rates,
the 5th- and 10th-percentile UE rates, and the fraction of the UE
rates below 1\,bit/s/Hz, which are computed from all the 2000 UE rates
(i.e., 250 realizations with $K=8$ UEs). To evaluate the separation of the
NCRs, we report the fraction of the NCR pairs closer than $d_{\min}$, the
normalized distance deficit $\Phi(\mathbf{x})/d_{\min}$, where
$\Phi(\mathbf{x})$ is given in~\eqref{eq:normalized_separation_penalty},
and the median distance between each NCR and its nearest NCR. Note that
the normalized distance deficit is an average over all the NCR pairs.

\section{Numerical Results}
\label{sec:results}

In this section, we compare the proposed PSO-based deployment with the
K-means deployment and the case without NCRs for $L=4,\ldots,10$ by using
the check set described in Section~\ref{sec:simulation}.

\subsection{Aggregate and Lower-Tail Rate Performance}

\begin{figure*}[h]
    \centering
    \begin{minipage}[t]{0.485\textwidth}
        \centering
        \includegraphics[width=\linewidth,height=0.29\textheight,keepaspectratio]{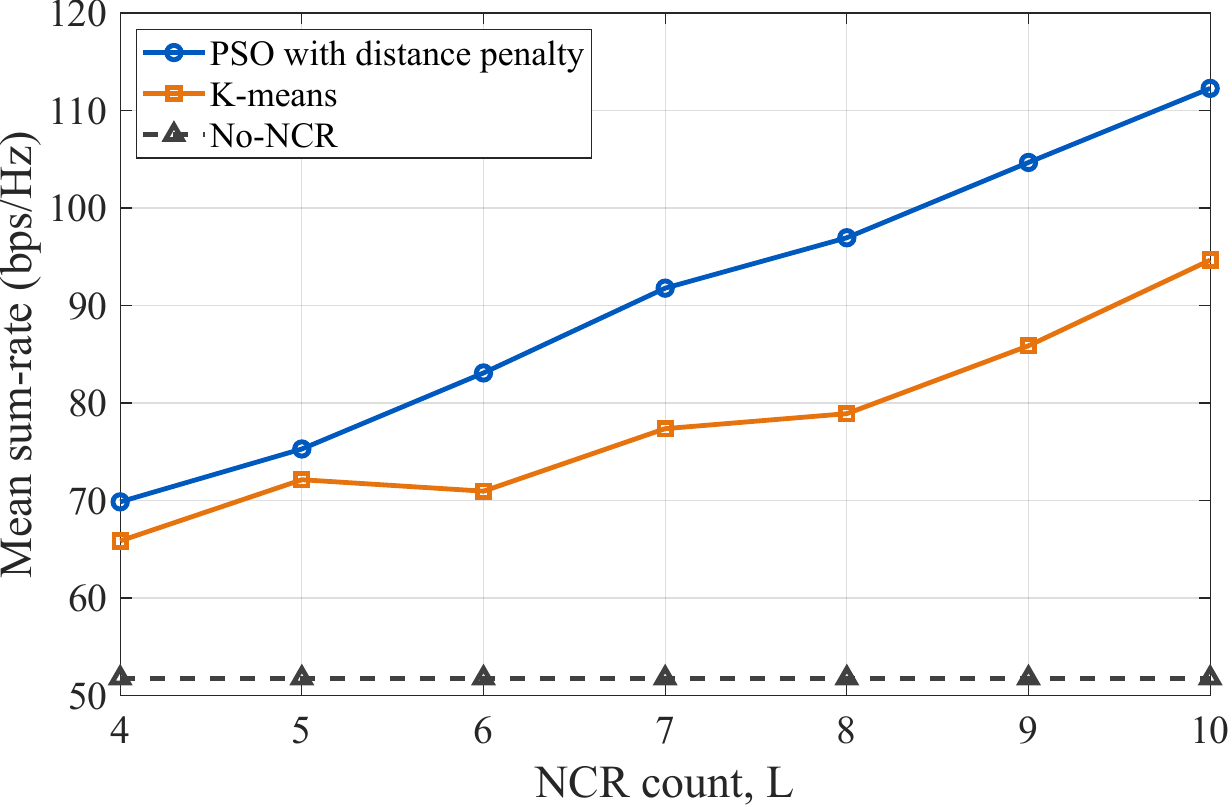}
        \par\smallskip{\footnotesize (a) Mean sum-rate}
    \end{minipage}\hfill
    \begin{minipage}[t]{0.485\textwidth}
        \centering
        \includegraphics[width=\linewidth,height=0.29\textheight,keepaspectratio]{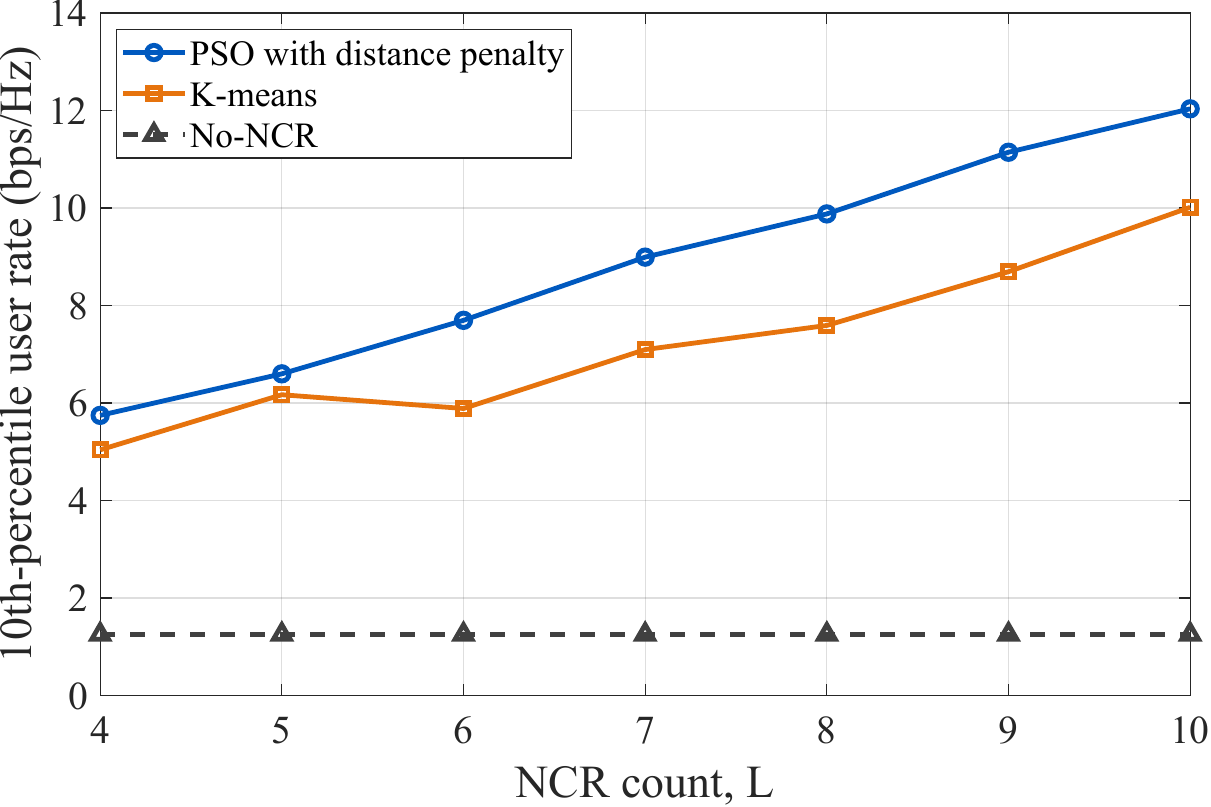}
        \par\smallskip{\footnotesize (b) 10th-percentile UE rate}
    \end{minipage}
    \caption{Performance versus the number of deployed NCRs for the
    proposed PSO method, K-means geometric baseline,
    and no-NCR direct reference. Panel (a) shows the mean sum-rate, and
    panel (b) shows the 10th-percentile UE rate.}
    \label{fig:performance_pair}
\end{figure*}

In Fig.~\ref{fig:performance_pair}(a), we plot the average sum-rate
versus the number of NCRs. With the proposed deployment, the average
sum-rate increases from 70\,bit/s/Hz with $L=4$ to 112\,bit/s/Hz with
$L=10$, whereas it is 52\,bit/s/Hz without NCRs. Moreover, the proposed
deployment provides a $4\%$--$23\%$ higher average sum-rate than the
K-means deployment, and the gain is $17\%$--$23\%$ when $L\geq 6$.
This is because the K-means deployment only spreads the NCRs over the
area, while the proposed method places them at the locations with good
channels to the BS and the UEs.

Fig.~\ref{fig:performance_pair}(b) shows the 10th-percentile UE rate,
i.e., the 90\% likely spectral efficiency. With the proposed deployment, it
increases from 5.8\,bit/s/Hz with $L=4$ to 12\,bit/s/Hz with $L=10$, and
it is higher than that of the K-means deployment for all the considered
values of $L$. When $L=10$, the 10th-percentile UE rate is 12 and
10\,bit/s/Hz with the proposed and K-means deployments, respectively,
while it is only 1.3\,bit/s/Hz without NCRs. Hence, the NCRs substantially
improve the performance of the most unfortunate UEs.

Similarly, the 5th-percentile UE rate of the proposed deployment
increases from 5\,bit/s/Hz with $L=4$ to 11.5\,bit/s/Hz with $L=10$.
Moreover, while $8.1\%$ of the UE rates are below 1\,bit/s/Hz without
NCRs, only one of the 2000 UE rates is below 1\,bit/s/Hz with the
proposed deployment when $L=4$, and none of them is below this value when
$L\geq 5$.

\subsection{Empirical UE-Rate Distribution}

\begin{figure}[!t]
    \centering
    \includegraphics[width=\columnwidth]{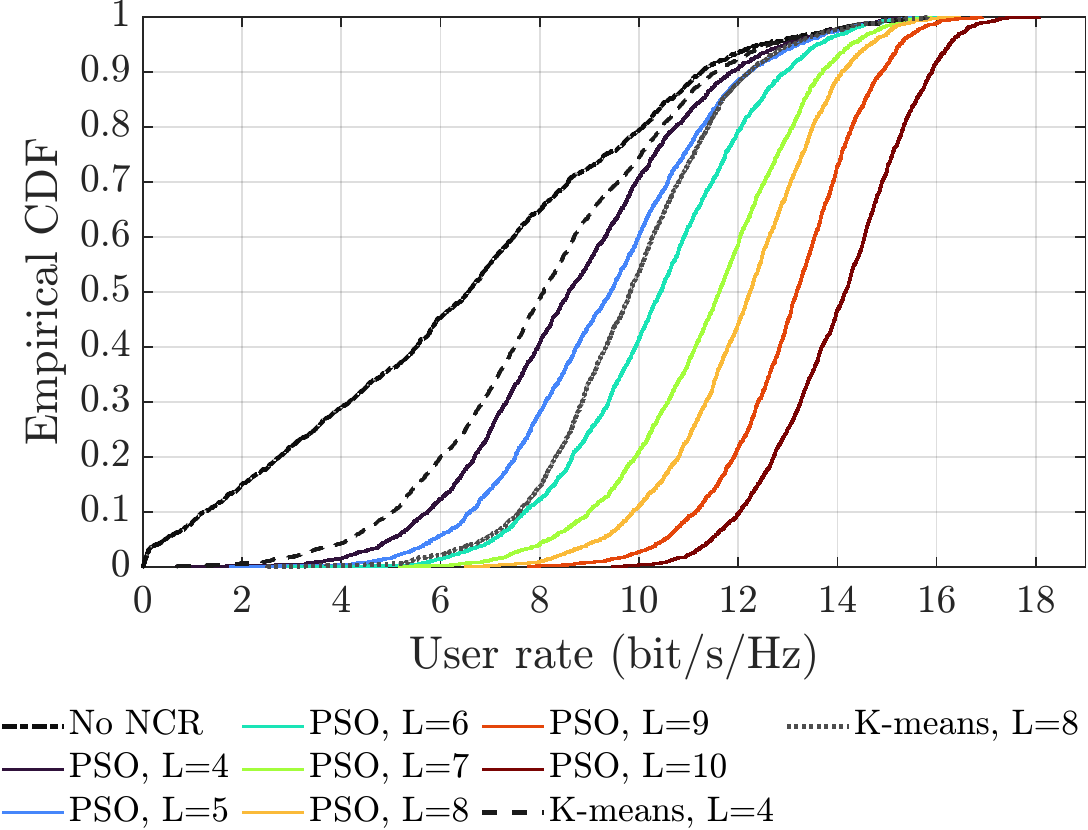}
    \caption{Empirical CDF of the UE rate for no-NCR operation,
    PSO with $L=4,\ldots,10$, and K-means
    with $L\in\{4,8\}$. Each curve pools 2000 check-set UE rates.}
    \label{fig:user_rate_cdf}
\end{figure}

In Fig.~\ref{fig:user_rate_cdf}, we plot the CDF of the UE rates for
the proposed deployment with $L=4,\ldots,10$, the K-means deployment with
$L=4$ and $L=8$, and the case without NCRs. For the K-means deployment, we
only show two values of $L$ for better readability.

As expected, the CDF curves of the proposed deployment shift to the
right as $L$ increases. The median UE rate is 6.6\,bit/s/Hz without
NCRs, while it is 8.6, 12.2, and 14.2\,bit/s/Hz with the proposed
deployment for $L=4$, $8$, and $10$, respectively. Moreover, the
10th-percentile UE rate of the proposed deployment is 5.8 and
9.9\,bit/s/Hz for $L=4$ and $L=8$, respectively, while it is 5.0 and
7.6\,bit/s/Hz with the K-means deployment.

\subsection{Convergence Behavior}

\begin{figure}[!t]
    \centering
    \includegraphics[width=\columnwidth]{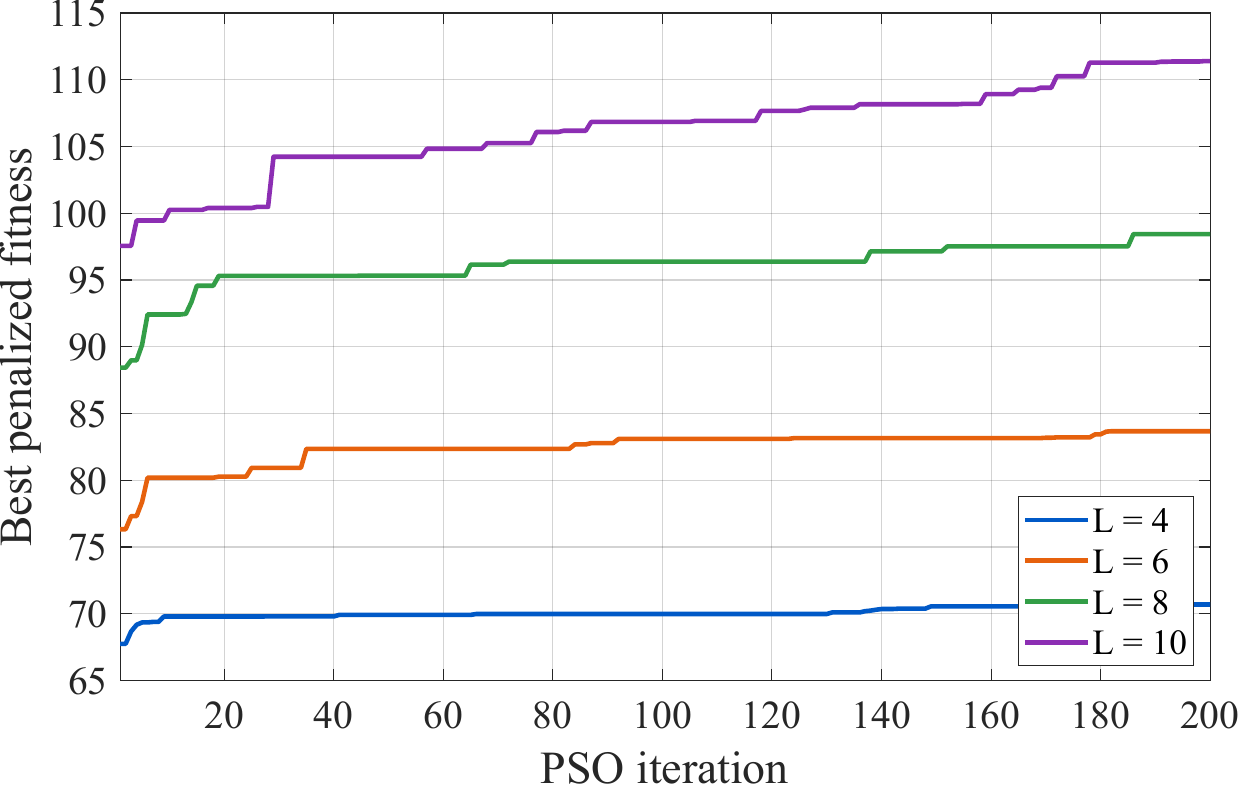}
    \caption{Best-so-far penalized fitness versus PSO iteration
    for $L\in\{4,6,8,10\}$.}
    \label{fig:pso_convergence}
\end{figure}

Fig.~\ref{fig:pso_convergence} shows the best fitness obtained so far
versus the PSO iterations for $L\in\{4,6,8,10\}$. For all values of $L$,
the fitness increases rapidly in the first iterations, and then only
small improvements are obtained. Note that the fitness values cannot be
compared for different values of $L$, since both the sum-rate and the
penalty depend on $L$.

\begin{figure*}[h]
    \centering
    \begin{minipage}[b]{0.31\textwidth}
        \centering
        \includegraphics[width=\linewidth]{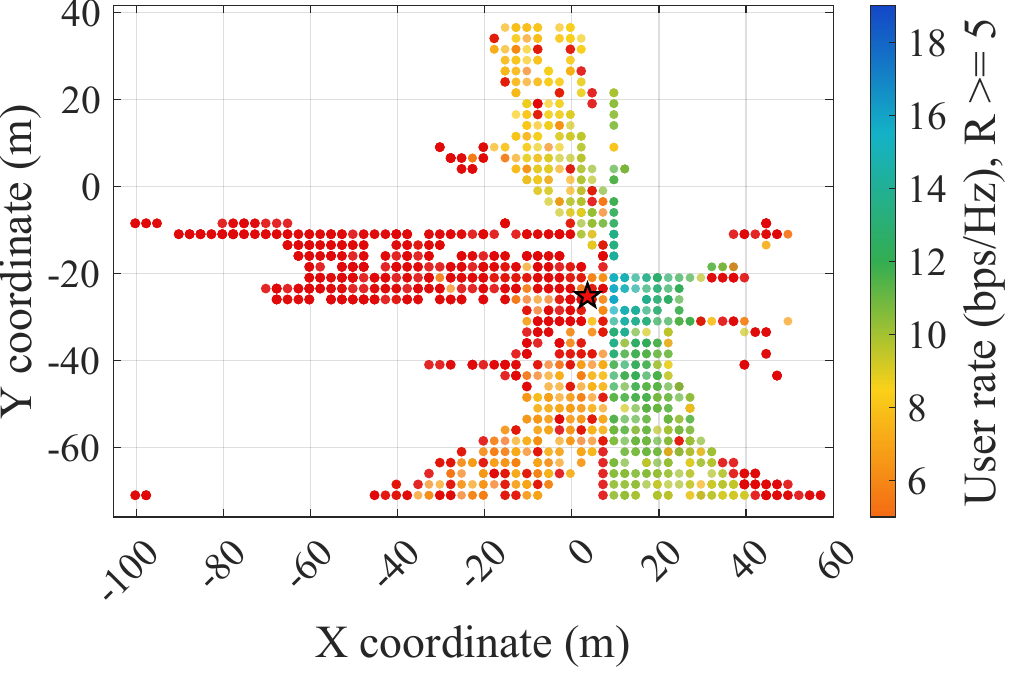}\par\smallskip{\footnotesize (a) No NCR}
    \end{minipage}\hfill
    \begin{minipage}[b]{0.66\textwidth}
        \centering
        \includegraphics[width=\linewidth]{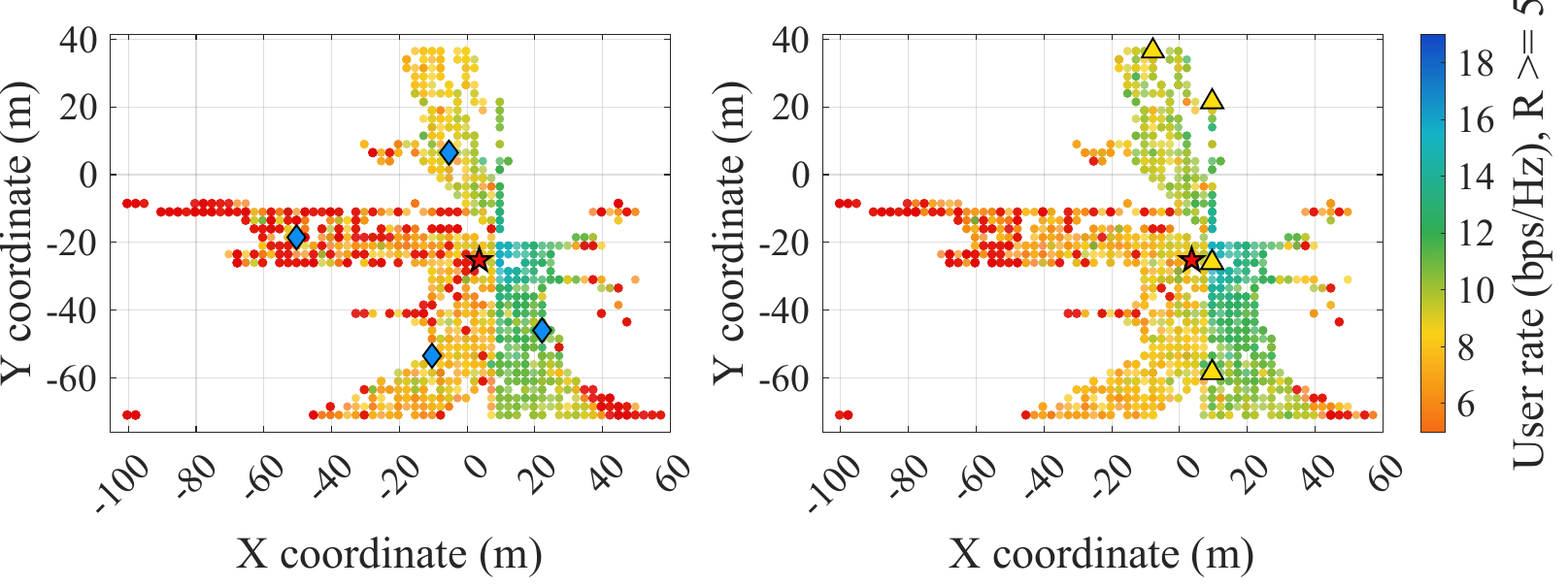}\par\smallskip{\footnotesize (b) $L=4$}
    \end{minipage}

    \medskip
    \begin{minipage}[b]{0.485\textwidth}
        \centering
        \includegraphics[width=\linewidth]{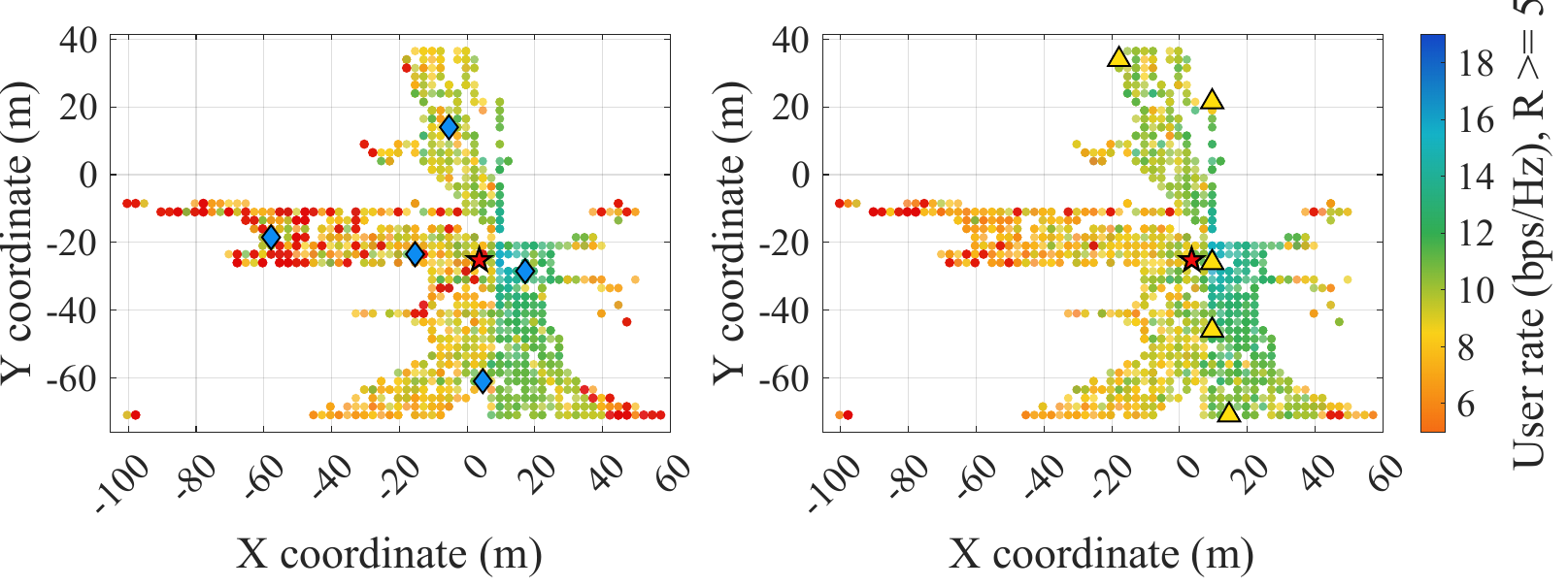}\par\smallskip{\footnotesize (c) $L=5$}
    \end{minipage}\hfill
    \begin{minipage}[b]{0.485\textwidth}
        \centering
        \includegraphics[width=\linewidth]{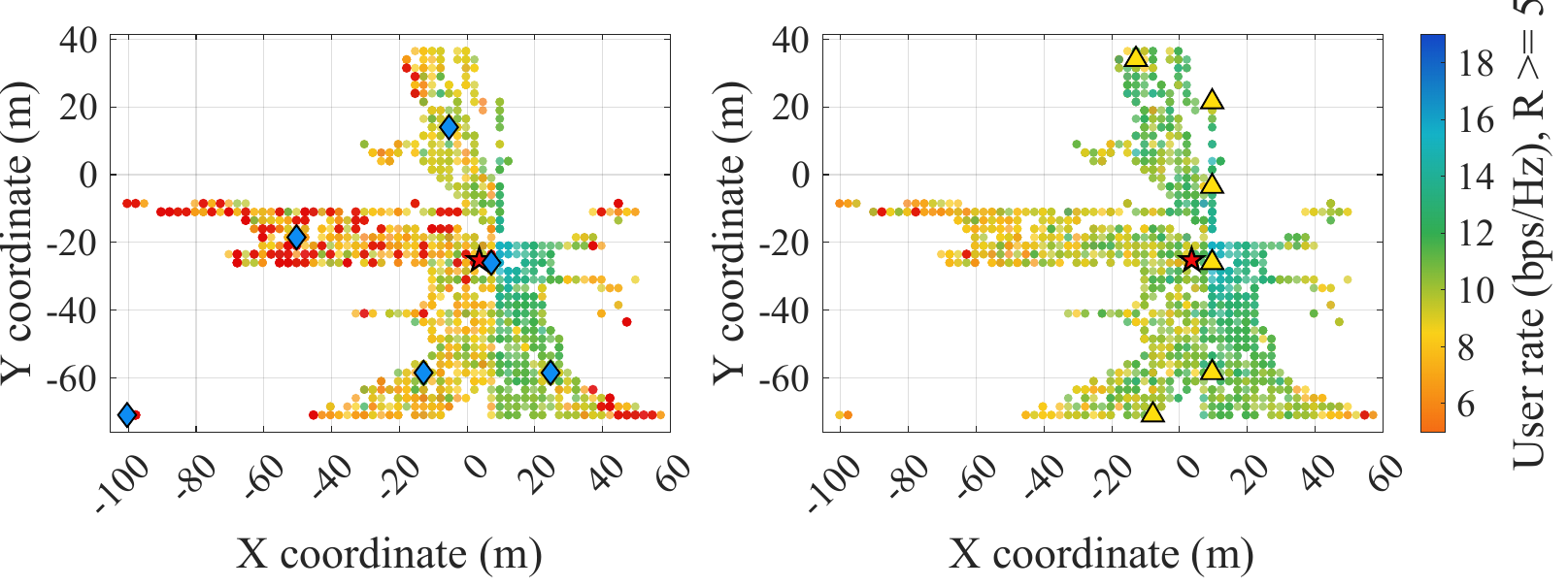}\par\smallskip{\footnotesize (d) $L=6$}
    \end{minipage}

    \medskip
    \begin{minipage}[b]{0.485\textwidth}
        \centering
        \includegraphics[width=\linewidth]{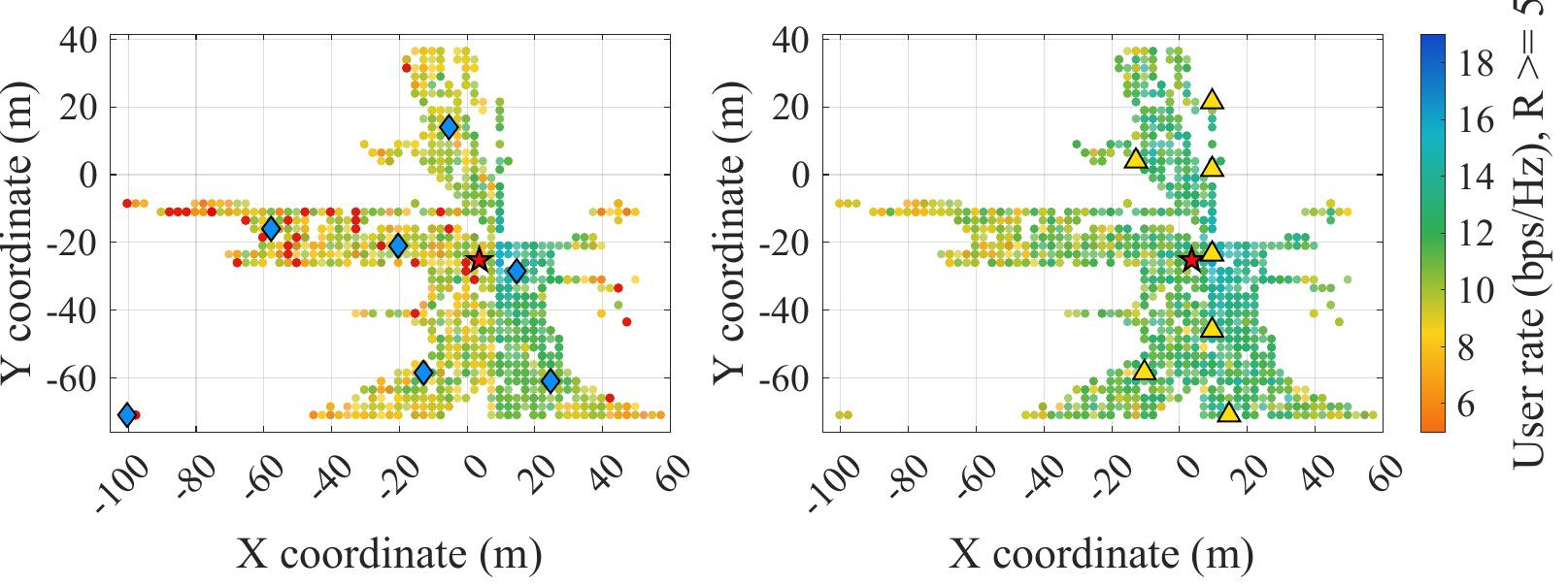}\par\smallskip{\footnotesize (e) $L=7$}
    \end{minipage}\hfill
    \begin{minipage}[b]{0.485\textwidth}
        \centering
        \includegraphics[width=\linewidth]{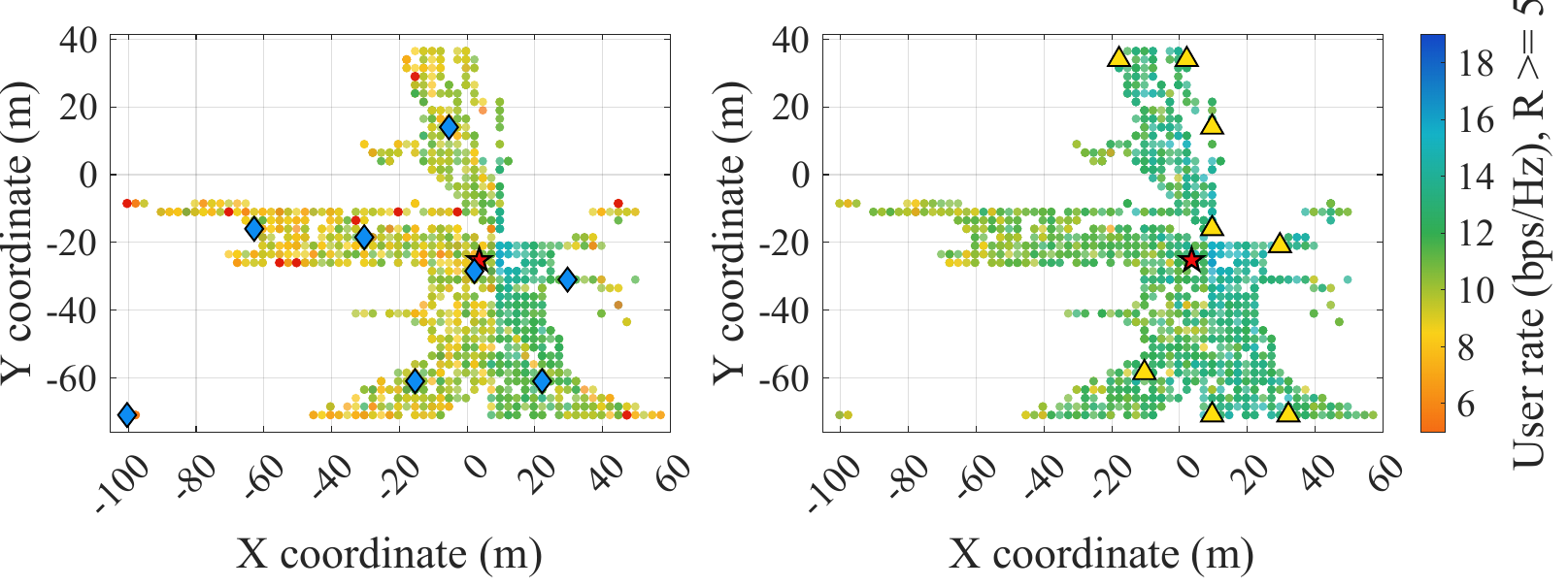}\par\smallskip{\footnotesize (f) $L=8$}
    \end{minipage}

    \medskip
    \begin{minipage}[b]{0.485\textwidth}
        \centering
        \includegraphics[width=\linewidth]{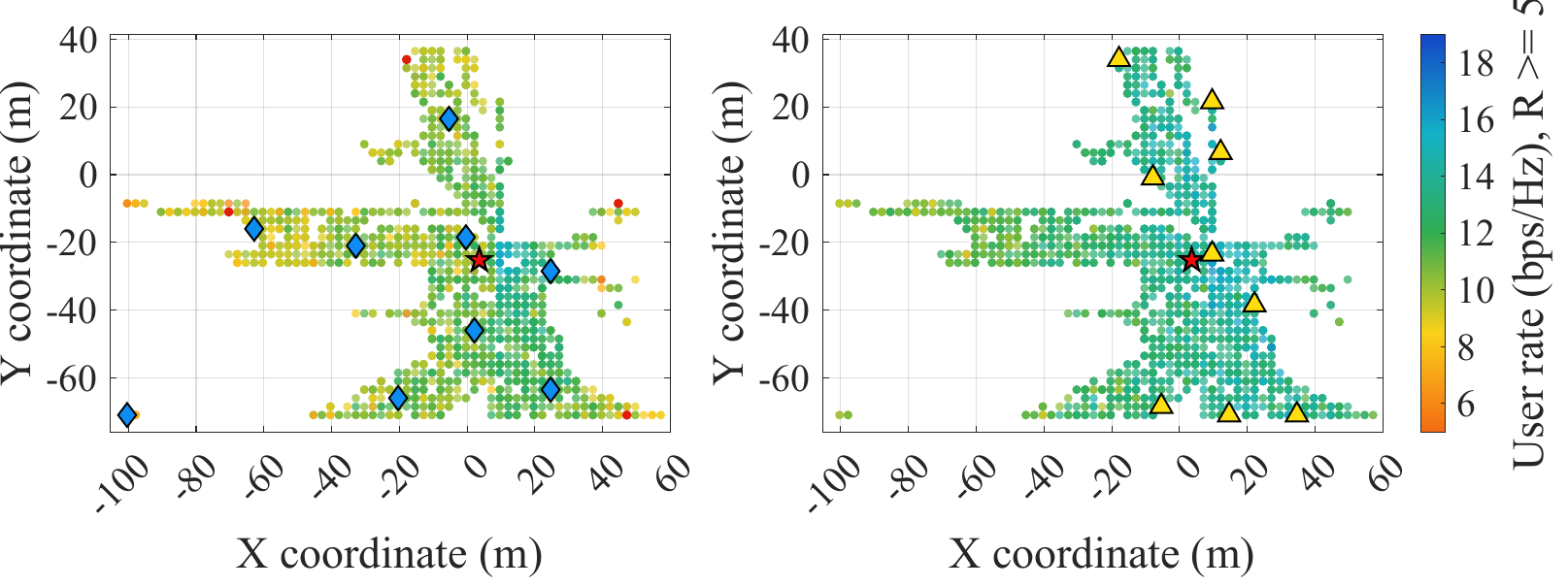}\par\smallskip{\footnotesize (g) $L=9$}
    \end{minipage}\hfill
    \begin{minipage}[b]{0.485\textwidth}
        \centering
        \includegraphics[width=\linewidth]{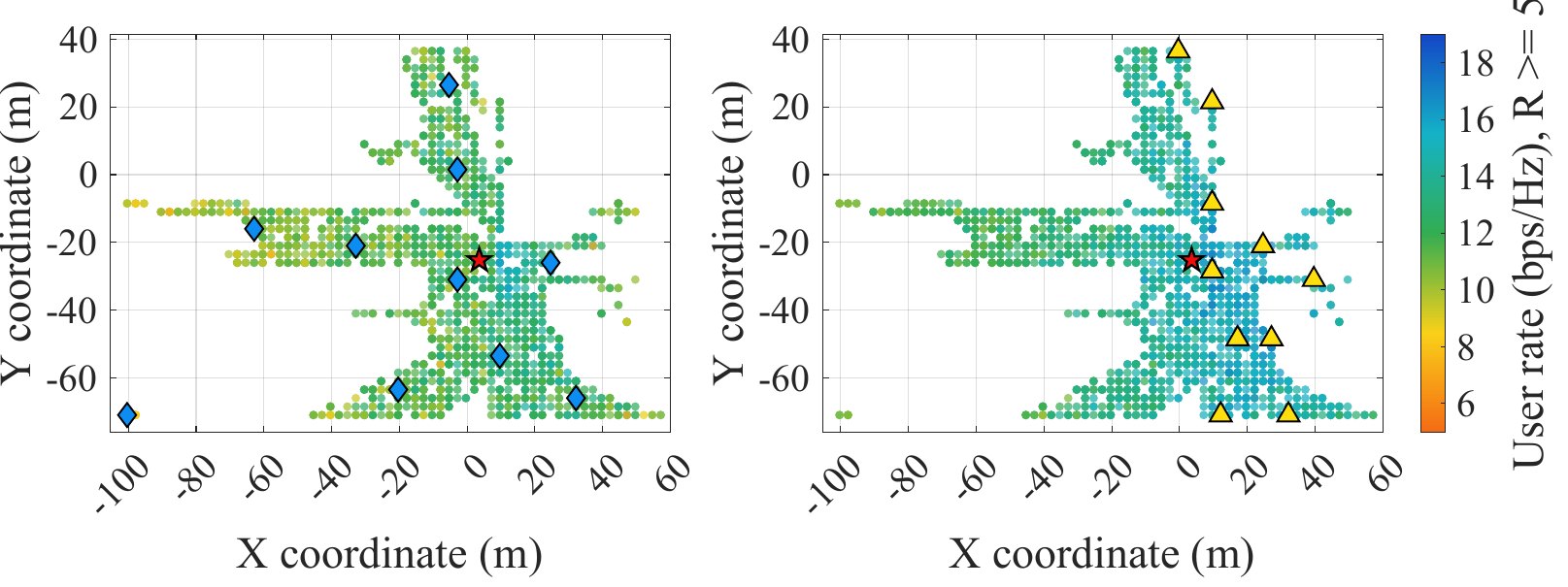}\par\smallskip{\footnotesize (h) $L=10$}
    \end{minipage}
    \caption{Spatial UE-rate maps for (a) no-NCR operation and
    (b)-(h) $L=4$-$10$. Each NCR-assisted panel shows K-means on the left and PSO on the right. Red marks
    samples below 5\,bit/s/Hz; higher rates use a common color scale.}
    \label{fig:rate_maps_all}
\end{figure*}
\subsection{Spatial Rate Maps}

In Fig.~\ref{fig:rate_maps_all}, we show the deployments and the UE
rates over the area for the case without NCRs and for the K-means and
proposed deployments with $L=4,\ldots,10$. Each map shows the 2000 UE
rates of the check set at the corresponding UE locations, where the UE
rates below 5\,bit/s/Hz are marked in red. Note that a grid point can be
selected as a UE location more than once and, hence, the overlapping
markers do not show an average rate at that location.

When $L$ is small, there are UE rates below 5\,bit/s/Hz with both
deployments, especially in the western and southern parts of the area.
As $L$ increases, the number of such UE rates decreases with the
proposed deployment, and none of the 2000 UE rates is below
5\,bit/s/Hz when $L=10$.

The deployments in Fig.~\ref{fig:rate_maps_all} are
substantially different. The K-means deployment spreads the NCRs over the
whole area according to the density of the candidate locations. Hence,
some NCRs are placed on the western street, where the UEs have low rates
without NCRs, i.e., where the channels to the BS are weak. Moreover, for
$L\geq 6$, one NCR is placed at an isolated candidate location in the
southwestern corner of the area. Since the benefit of an NCR is limited
by its channel to the BS, these NCRs provide only a small improvement.
For example, with $L=5$, the K-means deployment places an NCR on the
western street, but most of the UE rates on this street are still below
5\,bit/s/Hz. On the other hand, the proposed method places the NCRs
along the north-south street passing near the BS and in the eastern part
of the area, where the UEs have high rates even without NCRs and, hence,
the NCR-BS channels are strong. Although no NCR is placed on the western
street, the rates of the UEs on this street also improve when $L\geq 6$.
As $L$ increases, the additional NCRs are mostly placed in the eastern
and southeastern parts of the area, where the candidate locations with
strong channels to the BS are concentrated. This also explains why some
NCR pairs become closer than $d_{\min}$ when $L$ is large, as discussed
in the next subsection.

\subsection{Deployment Separation}

With the proposed deployment, all the NCR pairs are separated by at
least 20\,m when $L\leq 6$. As $L$ increases, it becomes more difficult to
separate the NCRs while placing them at the locations with good channels.
Hence, $3.6\%$--$5.6\%$ of the NCR pairs are closer than 20\,m when
$L=7,8,9$, and this fraction is $11.1\%$ when $L=10$. However, the
normalized distance deficit remains below $2\%$ for all values of $L$,
and the median distance between each NCR and its nearest NCR is between
18.0 and 27.8\,m. Hence, the soft penalty keeps the NCRs well separated on
average, while it allows a few closely spaced NCR pairs when this
improves the fitness.

On the other hand, all the NCR pairs are separated by at least 20\,m with
the K-means deployment for all values of $L$, although K-means does not
consider $d_{\min}$, since it spreads the NCRs over the area by
construction.

\section{Conclusion}
\label{sec:conclusion}

In this paper, we have optimized the locations of multiple NCRs in an
uplink multi-user massive MIMO system before deployment. The UE-BS and
NCR-BS channels have been obtained from the DeepMIMO ray-tracing dataset,
while the UE-NCR channels have been modeled statistically. Each deployment
has been evaluated by taking into account the limited NCR output power,
the noise amplified by the NCRs, the multi-user interference, and the
MMSE combining at the BS. We have proposed a PSO-based method to maximize
the average sum-rate, where a soft penalty discourages closely spaced
NCRs.

The simulation results in the DeepMIMO Los Angeles scenario show that
the proposed deployment provides a $4\%$--$23\%$ higher average
sum-rate than the K-means deployment for $L=4,\ldots,10$. Moreover, the
10th-percentile UE rate increases from 5.8 to 12\,bit/s/Hz as $L$
increases from 4 to 10, and none of the UE rates is below
1\,bit/s/Hz when $L\geq 5$. At the same time, the normalized distance
deficit remains below $2\%$.

Note that these results are obtained for a single urban scenario and a
statistical UE-NCR channel model. As future work, we are planning to
consider other ray-tracing scenarios and UE-NCR channel models, to
include the stability constraints due to the interaction between the
NCRs, and to jointly optimize the NCR locations and amplification
coefficients.

\subsection*{Acknowledgment of AI Assistance}

The authors used Claude (Anthropic) as an AI writing assistant during the
preparation of this manuscript. It was used to improve the language,
clarity, and organization of the text in the Abstract and in
Sections~\ref{sec:introduction}--\ref{sec:conclusion}, to help identify
related literature, and to draft parts of the discussion of the spatial
rate maps in Section~\ref{sec:results} based on the figures generated by
the authors. The system model, problem formulation, proposed method,
simulations, and numerical results are the authors' own work. All
AI-assisted text has been reviewed, edited, and verified by the authors,
who take full responsibility for the content of this paper.

\bibliographystyle{IEEEtran}
\bibliography{references}

\end{document}